\documentclass[11pt]{article}
\usepackage[margin=1in]{geometry}
\usepackage{amsmath,amssymb,amsfonts}
\usepackage{graphicx}
\usepackage{xcolor}
\usepackage{tikz}
\usetikzlibrary{arrows.meta}
\usepackage[hidelinks]{hyperref}

\title{Mechanism-Driven Input-Side Preprocessing for\\ Cross-View Radar Gait Recognition: A Fifteen-Line Ablation and Reproducibility Study}

\author{
Jiongliang Li$^{*}$, Dongping Huang, Peisheng Liang, Guolong Wang,\\
Xinyao Zhou, Kunpeng Wei, Yueliang Li, Wei Wang,\\
Lichun Fan, Pengfei Zhang, Jian Luan\\
\small \textit{Xiaomi Inc.}, Beijing, China\\
\small \{lijiongliang, huangdongping1, liangpeisheng, wangguolong,\\
\small zhouxinyao1, weiyang3, liyueliang, wangwei40, fanlichun1,\\
\small zhangpengfei, luanjian\}@xiaomi.com\\
\small $^{*}$Corresponding author: Jiongliang Li (lijiongliang@xiaomi.com)
}
\date{}

\begin{document}
\maketitle

\begin{abstract}
Cross-view recognition is the weakest protocol in millimeter-wave (mmWave) radar gait identification, whose dominant measurable distortion is geometric: the radial micro-Doppler observation makes a change of viewing angle $\theta$ scale the fore-aft frequency component multiplicatively, although we show below that this distortion, while real and measurable, is not by itself what limits retrieval. We ablate fifteen technical lines---a baseline, thirteen interventions and a batch-size study---on the MMRGait-1.0 dataset (121 subjects, 8 views, 3 clothing conditions) and find that \emph{input-side, capacity-free} preprocessing is the only reliably positive intervention. Activity-dependent (RA) spectrogram normalization lifts cross-view Rank-1 from 34.18\% to 40.29\%; SpecAugment-style masking stacked on top reaches \textbf{48.85$\pm$1.21\%} over three controlled seeds (+8.56 and +14.67 pt against single-run baselines). We report the multi-seed figure deliberately: a single unseeded run had produced 52.53\%, a favourable draw 3.7 pt above the seed mean and above all three seeds. Every subtractive transform, capacity-increasing module, energy-destroying normalization and larger input is neutral against the strongest capacity-free line or negative. We also implement the corresponding correction---a capacity-free re-anchoring that uses the view label to divide frequency offsets from zero by $|\cos\theta|$, inverts the fore-aft scaling of (1) exactly, and preserves the identity-bearing speed $v$---and it too fails ($-3.33$ pt): inverting the scaling exactly is therefore neither necessary nor sufficient on its own, and the gain is better explained by adaptive log-domain re-parameterization than by geometric alignment, although the two lines do not share an axis origin, so this attribution is not yet isolated. A controlled batch-size study shows that an eightfold larger batch preserves same-view generalization while cross-view retrieval collapses. On a view-fixed six-class activity dataset the same normalization yields only $+0.86$ pt, a single run far below the cross-view gain; consistent with, but not establishing, a cross-view-specific effect.
\end{abstract}


\section{Introduction}
Radar-based gait recognition has emerged as a privacy-preserving, illumination-robust alternative to camera-based person identification, with applications in smart homes, security surveillance, and ambient assisted living~\cite{stable2024,mds_pcgr}. The micro-Doppler spectrogram, obtained by short-time Fourier analysis of the radar echo, encodes the time-varying velocity of the torso and limbs and is the dominant representation for radar gait identification~\cite{mmrgait,glaglasgow,seifert2019}.

Despite steady progress, \emph{cross-view} recognition---retrieving a subject whose gallery samples never contain the query's viewing angle---remains the weakest protocol and the bottleneck for real deployment. The reason is physical rather than statistical: radar observes only the \emph{radial} velocity component, so the Doppler shift of the fore-aft component is scaled by $\cos\theta$, where $\theta$ is the angle between walking direction and line of sight; lateral sway and vertical bob enter through $\sin\theta$ and elevation and are not rescaled by this factor. Changing $\theta$ therefore re-scales the fore-aft frequency component multiplicatively, and any representation that is not invariant to this scaling will mis-match the same identity across views.

The natural response of the literature has been to increase model capacity. Prior work on the same dataset~\cite{stable2024} reaches 75.0\% cross-view accuracy using a high-capacity recipe---256$\times$256 input, a three-branch multi-scale temporal extraction (MSTE) backbone, batch size 128, and a composite loss---trained on a GPU. That recipe is a genuine advance, but it conflates two different questions: \emph{how much capacity does the problem need}, and \emph{what kind of operation actually removes the view nuisance}. This paper isolates the second question. We deliberately fix a small training set and a CPU-only budget, and ask which of the fifteen candidate changes is both effective and explainable. One caution on the 75.0\%: the split, gallery construction and Rank-1 convention used by~\cite{stable2024} are not necessarily those defined here, and we have not been able to verify them against the original. We therefore quote the number as an indication of what a high-capacity recipe achieves on this dataset, not as a directly comparable entry.

The answer, obtained by a controlled ablation, is \emph{input-side, capacity-free preprocessing}. Two input-side operations are reliably positive and add no learnable parameters: activity-dependent (RA) spectrogram normalization, which re-anchors the frequency axis to each sample's own active band, and SpecAugment-style time/frequency masking, which regularizes without adding capacity. The masking gain is measured only when it is stacked on RA; at its smallest width ($F{=}4$) the stack is below RA alone (38.16 against 40.29, Table~\ref{tab:sweep}), and there is no E0+SpecAugment control, so we treat the gain as an increment on RA rather than as an independent effect. Ten of the remaining table lines---subtractive transforms, capacity-increasing modules, and energy-destroying normalizations---are neutral or negative, including the one line that implements the physical model exactly; the eleventh is a fixed-anchor mel control that is only marginally positive ($+2.66$, 0.66 pt above the noise floor), and the fifteenth line, a batch-size study, closes the argument from the optimization side.

We stress that neither operation is itself new: both have been applied to radar human activity recognition~\cite{radarspecaugment,ra_norm}, and masking originates in speech recognition~\cite{specaugment}. Our contribution is the \emph{mechanism}: we explain why these two capacity-free operations work in cross-view gait identification---a retrieval task fundamentally harder than activity classification---and why the only seemingly reasonable alternatives fail. Three principles emerge, and they account for all fifteen lines at once, with one instructive exception that we test deliberately: a capacity-free, geometry-preserving correction of the $\cos\theta$ scaling, which the principles would predict to succeed and which in fact does not.

\subsection{Reproducibility as a First-Class Result}
During the preparation of this work we re-ran the best configuration under controlled random seeds and found that the originally reported single-run value of 52.53\% was not reproducible: three seeds gave 48.67\%, 50.13\% and 47.74\% (mean 48.85\%, sample standard deviation 1.21 pt; the population value is 0.99 pt). The single run sits 3.7 pt above that mean, outside the range of all three seeds. We therefore report the multi-seed estimate throughout and treat the gap as a result in its own right: on a dataset of this size, single-run ablation differences below about two points are not trustworthy. The conclusion for the re-seeded configuration survives the correction, but its magnitude does not; we report the corrected magnitude for that configuration, and the remaining lines are single runs bounded by the $\pm1.2$ pt uncertainty established there.

\subsection{Contributions}
\begin{itemize}
\item We establish the physical root cause of cross-view degradation ($f_{\mathrm{obs}}=v\cos\theta$), verify it quantitatively on this dataset (the torso peak follows $v_0\cos\theta$ to within at most 0.24~m/s, i.e.\ two to three resolution cells), and derive a testable criterion: a preprocessing must \emph{re-anchor} the frequency axis by a monotone (order-preserving) transformation, preserving the identity-bearing speed $v$, rather than \emph{subtract} it or \emph{add} model capacity.
\item We verify this criterion on fifteen lines. RA normalization (+6.11 pt, single run) and SpecAugment (three-seed mean, +8.56 pt on top of a single-run RA) are the only lines whose gain is large relative to single-run noise; every preprocessing alternative is capacity-free as well, but none exceeds $+2.7$ pt. We further document that the cross-view score rises with SpecAugment's mask width up to width 16 and does not improve beyond it: three seeds at width 16 give $48.85\pm1.21$ and three at width 24 give $47.69\pm6.18$, so the apparent further gain in single runs does not replicate.
\item We test the criterion's converse, which is the part we consider most informative: implementing the geometric correction \emph{exactly}---capacity-free, order-preserving, and preserving $v$---is \emph{negative} ($-3.33$ pt). The criterion is therefore not sufficient, and RA's benefit must be attributed to its adaptive log-domain re-parameterization rather than to geometric alignment: a fixed-anchor log filter bank with the same scale recovers only $+2.66$ pt of the $+6.11$, so the per-sample anchor and the compression are not yet separated.
\item We calibrate how far the ablation can be trusted by re-running the best configuration with three controlled seeds, and we show that a capacity-free pipeline at an eightfold larger batch preserves same-view accuracy while its cross-view retrieval collapses; no capacity-increasing line was retrained at that batch size, so this bounds the optimization confound rather than settling it.
\item We distill three transferable principles that explain the full set of positive and negative results---with one deliberate exception that we isolate and report---providing a mechanism-driven guide for radar cross-view preprocessing, and a warning that correct physical inversion is not by itself a useful route.
\end{itemize}

\section{Related Work}
\subsection{Radar Gait Recognition}
Micro-Doppler spectrograms were established as an identity cue for radar gait recognition in early work on in-home and through-wall sensing~\cite{seifert2019,chen2016}. Subsequent studies moved from hand-crafted features to deep convolutional descriptors, and more recent work fuses spectrograms with point-cloud or range-Doppler representations~\cite{mds_pcgr,hdnet2023}. MMRGait-1.0~\cite{mmrgait} introduced the first public radar spectrogram gait dataset organized explicitly by \emph{view} and \emph{clothing}, making the cross-view protocol measurable rather than anecdotal, and it is the benchmark used here.

\subsection{Cross-View and View-Invariant Gait}
View invariance has a long history in camera-based gait recognition~\cite{wan2018survey}, where it is usually addressed by view-conditional models, view transformation, or generative normalization. The radar case differs in one decisive respect: the nuisance is not an unknown projective map but a known one-parameter family, a multiplicative scaling of the frequency axis. This makes an \emph{input-side} correction feasible in a way that is not available to camera-based methods, and it makes the failure modes interpretable---which is what this paper exploits.

\subsection{Input-Side Normalization and Augmentation}
Activity-dependent resolution adjustment~\cite{ra_norm} and RadarSpecAugment~\cite{radarspecaugment} were both introduced for radar \emph{activity classification}, where the input is a view-fixed recording. Our cross-dataset experiment (Section~\ref{sec:crossdataset}) shows that neither transfers to that setting, which is itself evidence that their value here comes from cancelling the view-induced scaling rather than from a generic denoising or regularization effect. SpecAugment~\cite{specaugment} and its radar variants are capacity-free by construction, which is precisely the property our ablation isolates.

The operation we find most useful is not without precedent outside radar. Vocal tract length normalization (VTLN) in speech recognition rescales the frequency axis of each utterance to remove a speaker-specific multiplicative warp~\cite{pitz2005vtln}. RA can be read as a per-sample VTLN in which the warp factor is estimated from the spectrum's own energy profile rather than from a speaker model, and applied through a log filter bank rather than by resampling. This analogy is what makes RA's effectiveness against a multiplicative nuisance plausible, but it also bounds the claim: VTLN is a normalization of a nuisance, not a learning objective, and like RA it carries no capacity of its own.

\subsection{Metric Learning Losses}
Our backbone is trained with a CosFace classification head~\cite{cosface} jointly with a batch-hard triplet loss~\cite{hermans2017}. Margin-based cosine losses and their angular variants~\cite{arcface2021} are the standard choice for open-set-style retrieval, and proxy-based losses~\cite{proxyanchor2020,cameraproxy2021} are a common alternative, and metric-learning objectives have already been applied to radar sensing~\cite{radarmetric2022}. We deliberately keep the loss family fixed across all lines except the single center-loss line, which is included \emph{as} a capacity-increasing intervention: the ablation otherwise varies preprocessing, augmentation and backbone capacity, not the objective. This distinction matters for interpretation, because capacity-increasing losses (notably center loss and proxy heads) change the effective capacity, and our Principle~3 predicts that they should not help.

\section{Physical Root Cause and Problem Formulation}
\subsection{Retrieval Protocol}
We follow the retrieval-based, subject-independent protocol of MMRGait-1.0~\cite{mmrgait}. The first 74 subjects are used for training and the remaining 47 for evaluation, so no evaluation identity is ever seen during training. The gallery consists of NM01--04 (normal clothing, trials 1--4) across all eight views ($0^{\circ},30^{\circ},45^{\circ},60^{\circ},90^{\circ},300^{\circ},315^{\circ},330^{\circ}$). Queries are NM05--06 for same-wear, and BG01--02 / CT01--02 for cross-wear, where BG and CT denote the two alternative clothing conditions (backpack and coat).

\emph{Cross-view} retrieval means that when the query view is $v$, the gallery excludes $v$ and matching must proceed across the remaining seven angles. We additionally evaluate a \emph{joint} protocol in which the query is cross-wear \emph{and} cross-view simultaneously; this is the hardest condition in the dataset and is the one most likely to expose a method that only appears to work. All metrics are Rank-1 over the 47 evaluation identities, so chance performance is $1/47\approx2.1\%$.

\begin{table}[htbp]
\caption{Evaluation protocols. Gallery templates are the first four normal-clothing recordings (NM01--04) at all eight views; the restriction column removes templates for the listed protocols.}
\begin{center}
\small
\begin{tabular}{p{2.2cm}p{1.9cm}p{3.5cm}}
\hline
\textbf{Protocol} & \textbf{Query} & \textbf{Gallery restriction}\\
\hline
MV--NM & NM05--06 & none (same wear, all views)\\
Cross-view & NM05--06 & exclude query view $v$\\
Cross-wear BG & BG01--02 & all views\\
Cross-wear CT & CT01--02 & all views\\
Joint BG & BG01--02 & exclude query view $v$\\
Joint CT & CT01--02 & exclude query view $v$\\
\hline
\end{tabular}
\label{tab:protocol}
\end{center}
\end{table}

\subsection{Multiplicative Scaling of the Frequency Axis}
\label{sec:scaling}
\begin{figure}[htbp]
\centering
\begin{tikzpicture}[scale=0.9]
  \draw[->] (0,0) -- (5.4,0) node[right]{Doppler frequency $f$};
  \draw[->] (0,0) -- (0,3.0) node[above]{Energy};
  \draw[blue,very thick,smooth] plot coordinates {(0.7,0.1)(1.7,1.0)(2.6,2.3)(3.5,1.0)(4.5,0.1)};
  \draw[blue,dashed] (2.6,0) -- (2.6,2.2);
  \node[blue] at (2.6,2.6) {$f_{\mathrm{torso}}=v$};
  \node at (2.6,-0.85) {(a) $\theta=0^{\circ}$};
  \begin{scope}[yshift=-5.0cm]
    \draw[->] (0,0) -- (5.4,0) node[right]{Doppler frequency $f$};
    \draw[->] (0,0) -- (0,3.0) node[above]{Energy};
    \draw[orange,very thick,smooth] plot coordinates {(0.35,0.1)(0.85,1.0)(1.3,2.3)(1.75,1.0)(2.25,0.1)};
    \draw[orange,dashed] (1.3,0) -- (1.3,2.2);
    \node[orange,anchor=west] at (1.45,2.5) {$f_{\mathrm{torso}}=v\cos\theta$};
    \node at (2.6,-0.85) {(b) $\theta=60^{\circ}$};
  \end{scope}
\end{tikzpicture}
\caption{The same physical gait spectrum observed at two viewing angles. Changing $\theta$ scales the fore-aft frequency component by $\cos\theta$: the torso line moves from $v$ to $v\cos\theta$ and the fore-aft spectrum is compressed. The time axis is unaffected.}
\label{fig:mechanism}
\end{figure}
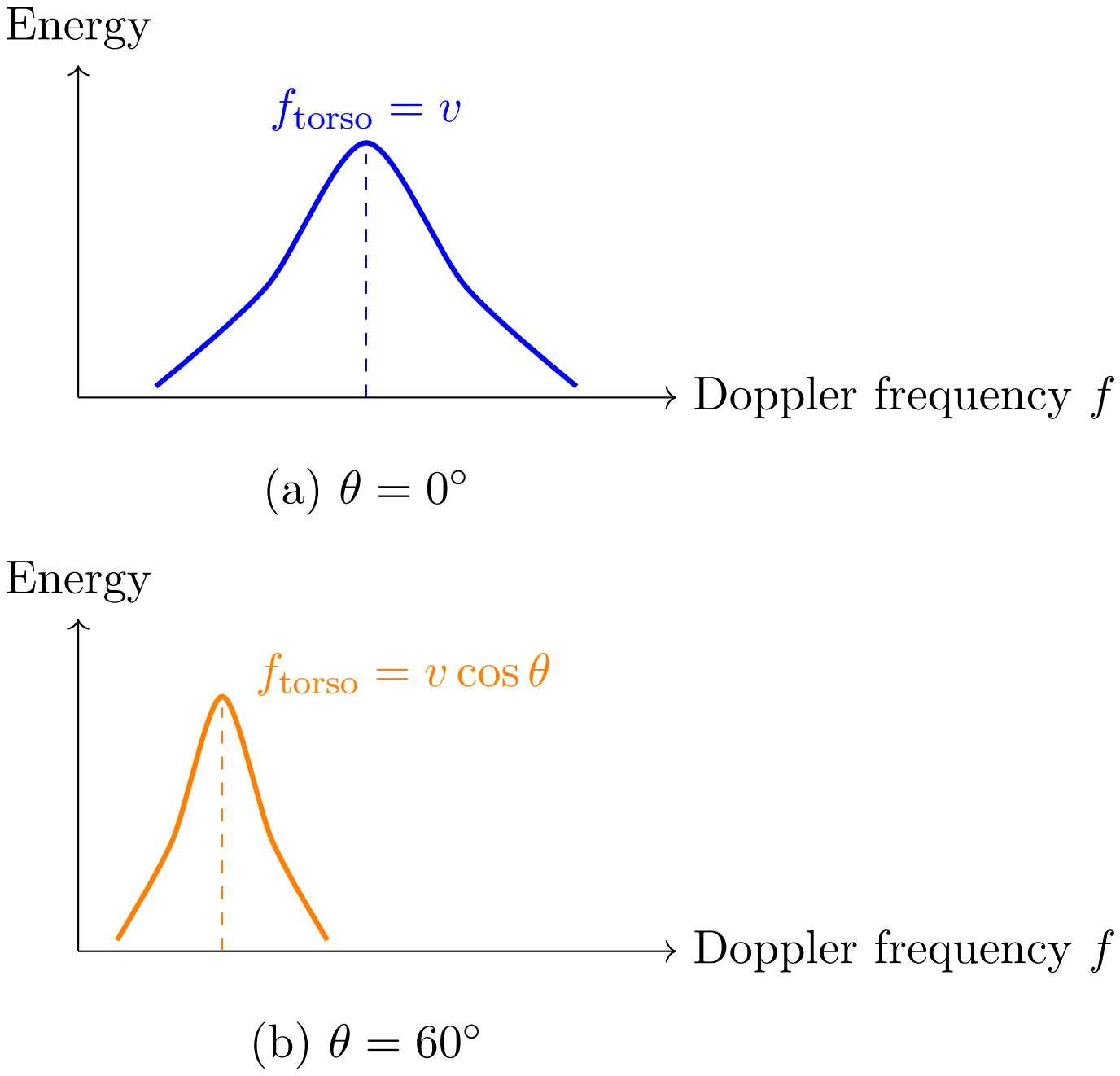

The micro-Doppler frequency of a body part moving with radial velocity $v_{\mathrm{rad}}$ is
\begin{equation}
f = \frac{2 f_c}{c}\, v_{\mathrm{rad}} = \frac{2 f_c}{c}\, v\cos\theta ,
\end{equation}
where $v$ is the speed of the part along the walking direction and $c$ the speed of light. A change of $\theta$ scales \emph{every} frequency component of the fore-aft motion by the same factor $\cos\theta$. The fore-aft component of the spectrogram therefore undergoes a multiplicative distortion along the frequency axis, while the time axis (step cadence) remains view-independent. This observation organizes all remedies below and is illustrated in Fig.~\ref{fig:mechanism}.

The relation is quantitatively verifiable on this dataset, because the released spectrograms are stored on a velocity axis spanning $-6.23$ to $+3.12$~m/s in 192 bins ($0.0490$~m/s per bin; the radar's native velocity resolution is $0.097$~m/s). Averaging the time-averaged power spectrum over 30 subjects in normal clothing, the torso peak sits at $-1.24$~m/s at $0^\circ$, $-1.12$~m/s at $45^\circ$, $-0.71$~m/s at $60^\circ$ and $0.00$~m/s at $90^\circ$. Across the eight views the peak magnitude correlates with $|\cos\theta|$ at $r=0.98$, and the residual against $v_0\cos\theta$ is at most $0.24$~m/s, i.e.\ at most two to three native resolution cells (five bins). Because each view is a separate recording, the subject's walking speed differs slightly between views, so this bounds the scaling rather than measuring it exactly; the scale-free check that the ratio of the $95\%$ limb-energy radius to the torso peak is view-invariant (1.40--1.56 over six of the seven non-orthogonal views, the exception being $60^{\circ}$ at $1.79$) confirms that the spectral \emph{shape} is likewise preserved up to a rescale. Equation~(1) is therefore numerically accurate on MMRGait-1.0, not merely a qualitative story.

One caveat on the scope of~(1) is worth stating. Equation~(1) describes the \emph{fore-aft} component of motion, which is what the torso line captures. The lateral sway of a walking body projects through $\sin\theta$, and vertical bob through an elevation term; neither is rescaled by $\cos\theta$. This is the most likely reason why the $90^{\circ}$ view does not fully collapse---the E0+RA value of 25.5\% is not chance---and why a full-axis rescaling by $|\cos\theta|$ mis-scales the sway term. We offer this as a hypothesis about the residual structure, not as a verified model: the dataset does not supply a body-frame decomposition that would let us separate the components. It also fixes what we mean by an \emph{exact} correction in Section~\ref{sec:physcontrol}: the correction is exact with respect to the fore-aft component of (1), and approximate for the full signal.

\subsection{A Testable Criterion}
\label{sec:criterion}
Equation (1) yields a testable prediction that separates the candidate preprocessing lines from the rest of the ablation; training-time augmentation is treated separately under Principle~3, and capacity-increasing modules fall under clause (b) below. For a \emph{deterministic preprocessing} transform, a valid correction must act on the frequency axis as a \emph{monotone re-parameterization}: it may re-parameterize the axis (so that the same physical $v$ lands at the same coordinate regardless of $\theta$), but it must not (a) delete the component that carries $v$, nor (b) introduce learnable parameters whose fitting is not supported by 74 training identities. A discrete implementation may resample or compress the axis---RA, for instance, maps 192 bins onto 128---so we do not require invertibility bin for bin; what matters is that the mapping is monotone and preserves the ordering of the energy distribution. Operations satisfying both conditions are ``capacity-free re-anchorings''. Operations that violate (a) are ``subtractive''; operations that violate (b) are ``capacity-increasing''. The ablation below is organized around this dichotomy.

We also test the criterion's converse, because a criterion that only post-dicts the positive lines is weak. Section~\ref{sec:physcontrol} implements the geometric correction of (1)---a capacity-free monotone re-anchoring that uses the known view label to rescale the velocity axis by $|\cos\theta|$, leaving $v$ untouched---and finds it \emph{negative}. The criterion is thus not sufficient: inverting (1) does not on its own produce the gain, and the origin of RA's benefit must be sought elsewhere.

\section{Input-Side Preprocessing}
We compare a family of preprocessing methods applied \emph{before} a fixed backbone, grouped by their action under the criterion above.

\subsection{Activity-Dependent (RA) Normalization}
RA normalization~\cite{ra_norm} detects the active frequency band of each sample from its energy profile using change-point detection, and uses the band half-width---the \emph{corner frequency} $f_c\propto\cos\theta$---as the anchor of a nonlinear logarithmic filter bank that re-anchors the frequency axis to its own active band. Because the transform is a fixed, smooth re-parameterization of the frequency axis rather than a subtraction, it preserves the torso and limb structure. Its anchor is \emph{adaptive}: each sample re-anchors to its own band, so no view label is required at inference time. We note that re-anchoring is closely related to, but not identical with, the geometric correction of (1); Section~\ref{sec:physcontrol} separates the two and shows that the log-domain re-parameterization---not the geometric alignment as such---is where the gain resides.

\subsection{SpecAugment Augmentation}
SpecAugment~\cite{specaugment} randomly masks a small number of time and frequency strips of the input spectrogram during training. It adds no model capacity and instead acts as a regularizer that enlarges effective data diversity. In a retrieval problem the relevant effect is not noise robustness per se but the prevention of sample-specific shortcuts: the network cannot rely on a single narrow spectral line if that line is periodically removed. We scan the mask width $F=T\in\{4,8,12,16,20,24\}$ pixels on a $112\times112$ input.

\subsection{Comparison Family}
To isolate the mechanism we contrast RA with three families of alternatives.
\emph{(i) Fixed-anchor log-frequency resampling} (``mel-style''): identical filter bank, but a fixed corner frequency rather than a per-sample adaptive anchor. This tests whether the logarithmic scale alone is sufficient.
\emph{(ii) Torso-based subtraction}: centroid zeroing (translate the axis so that the spectral centroid is at zero) and torso rescaling (divide the axis by an estimate of $f_{\mathrm{torso}}\propto v\cos\theta$). Both attempt to estimate and remove the view factor directly; by (1) they inexorably remove $v$ as well.
\emph{(iii) Cadence detrending}: a cadence velocity diagram obtained by removing the temporal mean and taking a Fourier transform along time, supplied as a \emph{second input channel} alongside the RA spectrogram. It adds a channel but no learnable module, and because the spectrogram channel is left intact it does not remove $v$; it is therefore a control on cadence information rather than on torso subtraction.

\subsection{Capacity-Increasing and Energy-Destroying Lines}
For completeness we also ablate three capacity-increasing modules---a center loss~\cite{wen2016center} (\emph{i.e.} an added class-centre parameter set), multi-scale temporal extraction (MSTE)~\cite{stable2024}, and a temporal convolutional head (TCN)---together with an architectural control, a standard ResNet-18 with a single global descriptor, and two further operations: spectral whitening (dividing each frequency bin by its temporal standard deviation) and doubling the input to $256\times256$ without additional data.

\section{Experimental Setup}
\subsection{Dataset}
MMRGait-1.0~\cite{mmrgait} contains 121 subjects recorded by an mmWave radar at eight azimuths and in three clothing conditions, with ten recordings per view (six in normal clothing and two in each clothing condition). After framing into micro-Doppler spectrograms, the shared input to all lines is a $112\times112$ single-channel image unless stated otherwise. Training uses the 74 training identities only ($\approx$5{,}900 samples); evaluation uses the remaining 47.

\subsection{Implementation}
All runs share the same backbone (a multi-stage ResNet with per-stage global-average-pooling branches and concatenated descriptors), a CosFace head~\cite{cosface}, a batch-hard triplet loss~\cite{hermans2017}, 15{,}000 iterations, $P{=}4$ identities per batch with $K{=}4$ samples each, learning rate $3\times10^{-4}$ with a cosine schedule, scale $s{=}30$, and gradient-norm clipping. Every experiment is run on a 24-core CPU without a GPU. The elements that change between lines are the preprocessing, the augmentation, the input resolution, the loss (center-loss line only) and, for one line, the backbone.

For reproducibility we record the remaining settings. The backbone is a $7\times7$ stride-2 stem followed by four stages of two ResNet basic blocks (64, 128, 256 and 512 channels); each stage ends in a global average pool and a 512-d linear embedding, and the four embeddings are concatenated into a 2048-d descriptor. RA normalization operates on the 192-bin stored spectrogram before resizing: it sums each spectrogram over time, smoothes the resulting frequency profile with a Gaussian kernel of width 10 bins, splits the axis at its midpoint, locates the active band with a two-change-point segmentation evaluated on the root-mean-square statistic, takes the corner frequency as the larger distance from that midpoint to a change point, and compresses 96 bins per half to 64 with triangular filters (192 to 128 bins). The splitting point is the axis midpoint (bin 96), not the true zero-velocity bin (128.3); this follows the DC-centred axis assumed by the original method, and we return to it in Section~\ref{sec:limits}. SpecAugment zeroes one frequency band and one time band per sample, with each width drawn uniformly on $[0,F]$. One 15{,}000-iteration run takes about 2.2~h on the CPU used here. The training and evaluation scripts are standalone MATLAB and will be made available from the authors on request.

\subsection{Evaluation}
We report Rank-1 under the six protocols of Table~\ref{tab:protocol}; the joint protocols are reported where the archived result table retained them, and ``--'' means not retained for that line rather than not evaluated. Unless otherwise stated, a single training run is reported; Section~\ref{sec:seeds} reports the multi-seed study that calibrates how much a single run can be trusted.

\section{Results}
\subsection{Main Ablation}
Table~\ref{tab:ablation} reports the ablation. Of the thirteen ablation lines, five lie above E0 on cross-view Rank-1: RA (+6.11), RA+SpecAugment (+14.67), center loss (+6.64), mel (+2.66) and cadence detrending (+1.86); torso rescaling, rerun with a corrected axis origin and scale, is 4.13 pt below E0. RA and RA+SpecAugment exceed the 2-pt single-run noise floor against their own baselines by a wide margin (+6.11 and +8.56, respectively; the RA and E0 baselines are single runs; only SpecAugment is re-seeded), and mel clears it by 0.66 pt; no other line does. The remaining two positive lines are not independent gains: center loss is only $+0.53$ over RA, and cadence is $4.25$ pt \emph{below} RA because its row stacks the cadence channel on an intact RA spectrogram. Every line that adds capacity lands at best within noise of RA (center loss, $+0.53$) and usually far below it, and every line that destroys the energy-amplitude structure is negative. Notably, the one line that implements the physical model of (1) exactly---and therefore passes the criterion of Section~\ref{sec:criterion} on paper---is also negative, which Section~\ref{sec:physcontrol} takes up in detail. All entries other than the multi-seed row of Section~\ref{sec:seeds} are single runs and should be read with the $\pm1.2$ pt cross-view uncertainty (and the larger protocol-specific values of Table~\ref{tab:seeds}) established there; deltas are differences of the two-decimal table entries.

\begin{table}[htbp]
\caption{Ablation on MMRGait-1.0 (Rank-1, \%). RA and RA+SpecAugment clear the 2-pt single-run noise floor against their own baselines (E0 and RA, respectively), and mel (+2.66 over E0) clears it by 0.66 pt, although every purely input-side alternative is capacity-free too. The geometric correction (the $\cos\theta$ rescale row) satisfies the criterion of Section~\ref{sec:criterion} yet is negative, which is the basis of the insufficiency argument. The centroid-zeroing row predates the axis-origin correction and is not used as evidence. Entries are single runs except the RA+SpecAugment row of Section~\ref{sec:seeds}.}
\begin{center}
\small
\setlength{\tabcolsep}{4pt}
\begin{tabular}{lcccccc}
\hline
\textbf{Configuration} & \textbf{MV--NM} & \textbf{Cross-view} & \textbf{CW BG} & \textbf{CW CT} & \textbf{Joint BG} & \textbf{Joint CT} \\
\hline
E0 (baseline)                     & 60.37 & 34.18 & 44.15 & 46.01 & 32.31 & 30.98 \\
E0 + RA                           & 62.37 & 40.29 & 49.60 & 50.40 & 37.90 & 38.03 \\
\textbf{E0 + RA + SpecAugment}    & \textbf{70.61}$^{\dagger}$ & \textbf{48.85}$^{\dagger}$ & \textbf{54.61}$^{\dagger}$ & \textbf{56.56}$^{\dagger}$ & \textbf{42.73}$^{\dagger}$ & \textbf{42.91}$^{\dagger}$ \\
\hline
E0 + mel (fixed anchor)      & 65.56 & 36.84 & 45.61 & 48.14 & -- & -- \\
E0 + $\cos\theta$ rescale$^{\ddagger}$ & 64.23 & 30.85 & 44.02 & 45.08 & 28.46 & 28.72 \\
E0 + torso rescale           & 62.10 & 30.05 & 44.68 & 46.28 & -- & -- \\
E0 + RA + cadence detrending          & 56.78 & 36.04 & 38.03 & 43.62 & -- & -- \\
E0 + centroid zeroing             & 59.71 & 28.86 & 38.96 & 43.22 & -- & -- \\
E0 + RA + center loss             & 60.77 & 40.82 & 45.61 & 46.54 & -- & -- \\
E0 + RA + MSTE                    & 52.53 & 31.25 & 39.63 & 39.49 & -- & -- \\
E0 + RA + TCN head                & 52.13 & 31.38 & 38.56 & 37.63 & -- & -- \\
E0 + RA + std.\ ResNet-18         & 63.96 & 32.05 & 45.74 & 46.54 & -- & -- \\
E0 + whitening               & 44.41 &  8.51 & 31.65 & 31.78 & -- & -- \\
E0 + RA + $256\times256$ input     & 53.06 & 33.78 & 36.84 & 42.15 & -- & -- \\
\hline
\multicolumn{7}{l}{\footnotesize $^{\dagger}$Mean of three controlled seeds (Table~\ref{tab:seeds}); sample standard deviations 1.5/1.2/1.1/3.1/1.8/2.1 pt.}\\
\multicolumn{7}{l}{\footnotesize $^{\ddagger}$Uses the view label to divide offsets from zero by $|\cos\theta|$; see Section~\ref{sec:physcontrol}.}\\
\multicolumn{7}{l}{\footnotesize Deltas in the text are relative to E0 unless the sentence names another baseline (RA for the stacked rows).}\\
\end{tabular}
\label{tab:ablation}
\end{center}
\end{table}

\subsection{Reproducibility: Multi-Seed Study}
\label{sec:seeds}
The best configuration (RA + SpecAugment, $F{=}T{=}16$) was re-run with three fixed random seeds that control weight initialization, class-head initialization and batch sampling. Table~\ref{tab:seeds} reports the result. The cross-view mean is 48.85\% with a sample standard deviation of 1.21 pt (0.99 pt under the population formula), and the three individual values are 48.67, 50.13 and 47.74. The originally reported single run of 52.53\% lies 3.68 pt above this mean---3.7 pt above the seed mean and above all three seeds. That gap is far outside the observed seed range, but $n=3$ is too small to justify a precise $z$-score. We therefore treat 52.53\% as a favourable draw, and use 48.85\% as the estimate of this configuration. Including the original run as a fourth sample changes the estimate only to 49.77\%$\pm$2.09 (sample).

\begin{table}[htbp]
\caption{Multi-seed study of the best configuration (Rank-1, \%). Seed variance is small but large enough to matter when comparing single runs.}
\begin{center}
\small
\begin{tabular}{lccc}
\hline
\textbf{Protocol} & \textbf{Seed 1} & \textbf{Seed 2} & \textbf{Seed 3} \\
\hline
MV--NM      & 72.34 & 69.68 & 69.81 \\
Cross-view  & 48.67 & 50.13 & 47.74 \\
CW BG       & 54.52 & 55.72 & 53.59 \\
CW CT       & 56.65 & 59.57 & 53.46 \\
Joint BG    & 40.69 & 44.28 & 43.22 \\
Joint CT    & 41.36 & 45.35 & 42.02 \\
\hline
\textbf{Protocol} & \multicolumn{3}{c}{\textbf{Mean $\pm$ std}} \\
\hline
MV--NM      & \multicolumn{3}{c}{70.61 $\pm$ 1.50} \\
Cross-view  & \multicolumn{3}{c}{\textbf{48.85 $\pm$ 1.21}} \\
CW BG       & \multicolumn{3}{c}{54.61 $\pm$ 1.07} \\
CW CT       & \multicolumn{3}{c}{56.56 $\pm$ 3.06} \\
Joint BG    & \multicolumn{3}{c}{42.73 $\pm$ 1.84} \\
Joint CT    & \multicolumn{3}{c}{42.91 $\pm$ 2.14} \\
\hline
\end{tabular}
\label{tab:seeds}
\end{center}
\end{table}

This has two consequences for the rest of the paper. First, the corrected gain over RA alone is $+8.56$ pt (40.29$\to$48.85; the RA baseline is a single run) rather than the $+12.24$ pt implied by the single run, and the gain over the raw baseline is $+14.67$ pt rather than $+18.35$. The direction and significance of every conclusion are unchanged: with a sample standard deviation near 1.2 pt, a gain of 8.6 pt is far outside seed noise. Second, any single-run difference below roughly 2 pt in Table~\ref{tab:ablation}---for example between center loss (40.82) and RA alone (40.29)---should not be interpreted as a real effect.

\subsection{Mask-Width Sweep and the Limits of Resolution}
Table~\ref{tab:sweep} reports the SpecAugment mask-width sweep on top of RA. The stack's cross-view score rises from 38.16\% at width 4---2.13 pt \emph{below} RA alone---to a maximum in the 16--24 range. The rise from width 4 to width 12 (38.16$\to$48.67) is monotonic and far larger than the seed uncertainty, and we consider it a robust effect. Beyond width 12 the single runs fluctuate (48.67, 52.53, 50.93 and 52.66 at widths 12, 16, 20 and 24), and a three-seed check at width 24 resolves the ambiguity: the three runs give 51.06, 40.56 and 51.46, i.e.\ $47.69\pm6.18$ (sample SD), against $48.85\pm1.21$ at width 16. The width-24 mean is therefore not higher than width 16, and its spread is five times larger; one width-24 seed falls to 40.56\%, at the level of RA alone. We therefore treat width 16 as the widest setting with a reproducible gain and do not recommend 24. The defensible statements are that the score rises monotonically from width 4 to 12, far outside seed noise, so that the gain over RA grows from $-2.13$ to $+8.38$ pt, and that neither score nor gain improves beyond width 16, i.e.\ at 14\% of the input width.

\begin{table}[htbp]
\caption{SpecAugment mask-width sweep stacked on RA (cross-view Rank-1, \%). All single runs except where noted; the width-16 and width-24 configurations re-run with three seeds give 48.85$\pm$1.21 (Table~\ref{tab:seeds}) and 47.69$\pm$6.18.}
\begin{center}
\footnotesize
\setlength{\tabcolsep}{4pt}
\begin{tabular}{lcccccc}
\hline
\textbf{Mask width} $F{=}T$ & 4 & 8 & 12 & 16 & 20 & 24 \\
\hline
\textbf{Cross-view (\%)} & 38.16 & 46.14 & 48.67 & 52.53 & 50.93 & 52.66 \\
\hline
\end{tabular}
\label{tab:sweep}
\end{center}
\end{table}

\subsection{Large Batch Does Not Recover Cross-View Invariance}
\label{sec:batch}
This section reports the fifteenth line of the ablation, a batch-size study that tests Principle~3 from the optimization side. Principle~3 claims that capacity is the problem. A natural objection is that the capacity-increasing lines of Table~\ref{tab:ablation} were all trained at batch size 16, whereas high-capacity recipes are normally trained at much larger batches~\cite{stable2024}, and large-batch training is itself known to shift the generalization behaviour of deep networks~\cite{largebatch2016}; the negative results could therefore reflect an unfavourable optimization regime rather than an intrinsic capacity limit. Our initial motivation for this study was exactly that confound. Table~\ref{tab:batch} reports the controlled test: the same multi-stage backbone with the same 112$\times$112 input with RA + SpecAugment, but at batch size 128 ($P{=}32$, $K{=}4$).

\begin{table}[htbp]
\caption{Batch-size study at 112$\times$112 with RA + SpecAugment. ``Same-view'' and ``cross-view pair'' are measured on the 47 unseen identities with a single-view gallery ($0^{\circ}$ and $0^{\circ}\!\to\!60^{\circ}$ respectively), to separate within-view generalization from cross-view alignment. The same-view and CV-pair cells are single runs; the Joint BG cell of the RA+SpecAugment row is the three-seed mean of Table~\ref{tab:seeds}. The full eight-view cross-view average (the mean of the eight per-view cross-view Rank-1 values) is 4.65\% in both large-batch runs, against 48.85\% at batch 16.}
\begin{center}
\footnotesize
\setlength{\tabcolsep}{4pt}
\begin{tabular}{lccccc}
\hline
\textbf{Run} & \textbf{Batch} & \textbf{Steps} & \textbf{Same-view} & \textbf{CV pair} & \textbf{Joint BG}\\
\hline
B2a & 128 & 2000 & 82.98 & 12.77 & 6.25 \\
B2b & 128 & 4000 & 87.23 & 23.40 & 3.72 \\
\hline
RA (b16)      & 16 & 15000 & 76.60 & 31.91 & 37.90 \\
RA+Spec (b16) & 16 & 15000 & 85.11 & 34.04 & 42.73 \\
\hline
\end{tabular}
\label{tab:batch}
\end{center}
\end{table}

Two observations follow. First, the large-batch models \emph{preserve} within-view generalization to unseen identities (83--87\%, comparable to the 85.1\% of the batch-16 model), yet their cross-view retrieval \emph{collapses}: the six-protocol joint evaluation at batch 128 gives 6.25/3.99\% and 3.72/4.92\% joint BG/CT, and the full eight-view cross-view average is 4.65\% in both runs, against 48.85\% at batch 16. The exact coincidence of those two averages is not a transcription error: the two runs have different per-view profiles that happen to average to the same value. Second, doubling the step budget from 2000 to 4000 (with the learning rate raised from $3\times10^{-4}$ to $6\times10^{-4}$ in proportion) raises the single-view-pair cross-view score from 12.77\% to 23.40\%, while Joint BG falls from 6.25\% to 3.72\% and Joint CT rises from 3.99\% to 4.92\%. The pair protocol and Joint CT therefore show a slow upward trend that we cannot extrapolate, whereas Joint BG moves the other way. We read this as evidence that large batches substantially delay, rather than overcome, the acquisition of cross-view invariance; the asymptotic value is not measured here, and the joint variants disagree on the trend, which we report rather than resolve. What is clear is that a capacity-free pipeline at batch 128 does not approach its batch-16 accuracy at the budgets tested. No capacity-increasing line was retrained at this batch size, so the capacity half of the confound is narrowed rather than resolved; the evidence therefore leans towards Principle~3 without settling it, and it is bounded by the unequal step budgets.

We note a methodological caveat: at 2000 and 4000 steps these runs are not step-matched to the 15{,}000-step baselines, and a fully step-matched large-batch run would be needed to establish the exact asymptote. That run costs roughly an order of magnitude more compute on the CPU used here, and the trend across the two step budgets already points away from a capacity benefit. Second, the same-view and pair cells of Table~\ref{tab:batch} come from a separate diagnostic evaluation of the same networks rather than from the joint-protocol evaluator; its outputs are archived with the results.

\subsection{Per-View Behaviour and the $90^{\circ}$ Blind Spot}
\begin{figure}[htbp]
\centering
\includegraphics[width=\linewidth]{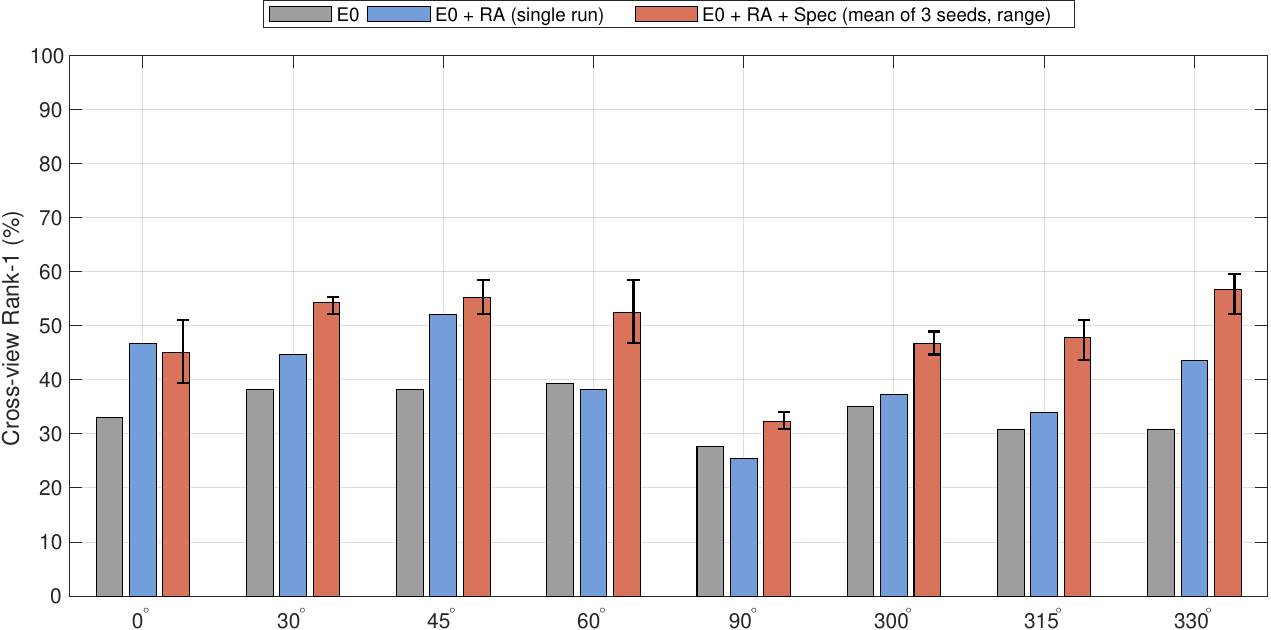}
\caption{Per-view cross-view Rank-1 (\%) for E0, E0+RA (single run) and E0+RA+SpecAugment (mean of three seeds; whiskers span the seed range). RA's gain is concentrated at $0^{\circ}$, $45^{\circ}$ and $330^{\circ}$; SpecAugment improves seven of the eight views, including the hardest $90^{\circ}$ one, but does not remove the shared blind spot.}
\label{fig:perview}
\end{figure}

Fig.~\ref{fig:perview} reports cross-view Rank-1 per query view. RA's benefit is concentrated at the frontal and near-frontal views ($0^{\circ}$, $45^{\circ}$, $330^{\circ}$; +13.8, +13.8 and +12.7 pt over E0), i.e.\ where $\cos\theta$ is large; we originally read this as direct support for Principle~1, but the control of Section~\ref{sec:physcontrol} shows that the exact geometric correction is itself negative, so the concentration of RA's gain at these views is better described as an empirical regularity of the log-domain re-parameterization than as evidence of geometric cancellation. SpecAugment then improves seven of the eight views and, notably, lifts the hardest $90^{\circ}$ view from 25.5\% to a three-seed mean of 32.3\% (range 30.9--34.0). At $90^{\circ}$ the fore-aft Doppler vanishes while lateral sway still projects onto the line of sight; the dominant spectral content is therefore lost to the radial projection, and no input-side re-parameterization recovers it, and the exact correction of Section~\ref{sec:physcontrol} leaves such queries untouched by construction. That every method shares this blind spot, and that only a capacity-free regularizer partially mitigates it, is consistent with the mechanism.

\emph{Scale-disjoint protocol.} The default cross-view protocol removes only the query view, so a near-mirror view of the same identity can remain in the gallery. We therefore re-evaluated the headline configurations with the entire mirror scale class removed ($30^{\circ}/330^{\circ}$, $45^{\circ}/315^{\circ}$ and $60^{\circ}/300^{\circ}$ all excluded). Every score falls but the ordering is unchanged: E0 from 34.18\% to 32.18\%, RA from 40.29\% to 39.23\%, and the three seeds from 48.67/50.13/47.74 to 45.74/48.54/47.07 (mean 48.85\% to 47.12\%). The RA gain over E0 changes from $+6.11$ to $+7.05$ pt and the three-seed stack over RA from $+8.56$ to $+7.89$ pt, so the conclusions do not depend on gallery views adjacent to the query; the absolute level of the best configuration is about 1.7 pt lower under the stricter protocol.

\subsection{Control: the Exact Geometric Correction Fails}
\label{sec:physcontrol}
The criterion of Section~\ref{sec:criterion} admits a direct control that, to our knowledge, has not been reported for radar gait. Because the released spectrograms are stored on a velocity axis, (1) can be inverted \emph{exactly}: with $i_0$ the zero-velocity bin, the output samples the axis at $i_0+(i-i_0)|\cos\theta|$; a source offset $d$ therefore appears at $d/|\cos\theta|$, mapping $f=v\cos\theta$ to $v$. The operation is a monotone re-anchoring of the axis, adds no parameter, estimates nothing from the content, and leaves the absolute walking speed $v$---the identity cue---untouched. At $\theta=90^{\circ}$ the factor is zero and the inverse is undefined; those samples pass through unchanged, which we treat as the limiting case rather than a valid rescaling. It therefore satisfies both clauses of the criterion and is by construction the most favourable member of the geometric family; the earlier centroid-zeroing and torso-rescaling lines do not test the same hypothesis, since both renormalize $v$ away; centroid zeroing also used an axis origin that is wrong by 32 cells for this dataset, and the torso line is reported here from a rerun with the origin and scale factor both corrected (Table~\ref{tab:ablation}). The RA filter bank splits at the same midpoint, which we note in Section~\ref{sec:limits}.

It nevertheless loses 3.33~pt of cross-view Rank-1 (30.85\% against 34.18\%) and 3.85/2.26~pt in the joint BG/CT protocols (28.46/28.72 against 32.31/30.98), while \emph{improving} same-view retrieval to 64.23\%---3.9 pt above the E0 baseline and comparable to the strongest single-run lines. The change is not uniform across views: cross-view Rank-1 falls by 5.3, 3.2, 11.7 and 14.9 pt at $30^{\circ}$, $45^{\circ}$, $60^{\circ}$ and $90^{\circ}$, rises by 6.4 and 7.4 pt at $315^{\circ}$ and $330^{\circ}$, and is essentially unchanged at $300^{\circ}$ ($-1.1$ pt). At $0^{\circ}$ the query itself is unchanged by construction ($\cos\theta=1$), so the 4.3 pt drop there is attributable entirely to the rescaled gallery; at $90^{\circ}$ the mirror argument applies---the query passes through untouched, so the 14.9 pt drop there is likewise a gallery effect. The sign also reverses between the two sides of the arc in a single run: the mirrors of $30^{\circ}$ and $45^{\circ}$ gain where those views lose. The horizontal model of~(1) predicts no such asymmetry, and we have no explanation for it. Two artefacts were excluded. Resampling in the stored dB domain rather than in linear power changes peak heights by at most 1.33 dB and the overall energy by at most 0.81 dB over 263 recordings---too little to account for 3.33 pt; and the model is not under-trained, since its same-view accuracy exceeds the E0 baseline by 3.9 pt (64.23 against 60.37\%).

We read this as follows. The distortion of (1) is real and measurable (Section~\ref{sec:scaling}), but inverting it exactly, as implemented, does not by itself improve cross-view retrieval: the spectrum remains identity-discriminative at every view, and forcing all views onto a common frequency scale removes within-view variation that the embedding was exploiting without placing the views on a common manifold. The gain of RA must therefore lie in its log-domain re-parameterization rather than in geometric alignment as such; whether the adaptive anchor, the compression, or their interaction carries it is not separated here, and the two lines do not share an axis origin (Section~\ref{sec:limits}). This also reconciles an otherwise puzzling observation: RA also improves cross-wear accuracy, where the clothing change is independent of $\cos\theta$.

\subsection{Failure Analysis: Subtraction, Energy Destruction, Resolution}
\label{sec:failure}
\emph{Fixed anchor is insufficient.} The mel-style control applies the same filter bank to every sample, with a corner frequency fixed at 48 bins---half the 96-bin half-axis, a bandwidth of about $2.35$~m/s at $0.049$~m/s per bin---rather than estimated per sample; the value was not swept. It underperforms RA by 3.45 pt, although it clears the noise floor over E0 by 2.66, which suggests that per-sample re-anchoring matters; with a single fixed anchor and no sweep, however, we cannot say whether a differently chosen fixed anchor would close the gap. Section~\ref{sec:physcontrol} narrows this further: the gain is not the geometric alignment either, since the exact $\cos\theta$ correction is negative. The lines that clear the floor share a \emph{compressive} re-parameterization of the frequency axis, whose benefit we attribute to regularization rather than to geometry; adaptivity remains a candidate component rather than an established one.

\emph{Any torso-based compensation discards $v$.} Torso rescaling, rerun with the axis origin and scale factor both corrected, loses 4.13 pt against E0 and 10.24 pt against RA, and therefore fails as a remedy for the view nuisance. The centroid-zeroing row predates the axis-origin correction and is not used as evidence here (Table~\ref{tab:ablation}). Equation (1) explains why: $f_{\mathrm{torso}}=v\cos\theta$ couples identity ($v$) with view ($\cos\theta$), and a single spectrogram does not determine the factorization, so removing the torso line necessarily removes part of $v$.

\emph{Capacity does not help.} Center loss adds a class-centre matrix and is neutral (40.82 vs.\ 40.29, i.e.\ within seed noise); MSTE ($-9.04$), a TCN head ($-8.91$) and a standard ResNet-18 ($-8.24$) all degrade cross-view accuracy. The MSTE figure was reproduced exactly by a completed 15{,}000-iteration rerun with the current implementation; its gap to RA is far outside the $\pm1.2$ pt single-run spread, so that floor does not apply here. The centre-loss and temporal modules add parameters that 74 identities cannot support, and MSTE and the TCN head also change the temporal receptive field for reasons unrelated to (1). The standard ResNet-18 replaces the four per-stage heads with one and has fewer parameters, so it is an architectural control, not a capacity test; we do not read its failure as evidence either way.

\emph{Energy destruction and larger input hurt.} Spectral whitening---dividing each frequency bin by its temporal standard deviation---amplifies the noise floor and flattens the torso line, collapsing cross-view to 8.51\% ($-25.67$ pt against E0). Enlarging the input to $256\times256$ without adding data also overfits ($-6.51$ pt). Both confirm that the energy-amplitude structure of the micro-Doppler spectrum is itself identity-bearing, and that any growth in capacity or input resolution must be matched by data volume.

\subsection{Cross-Dataset Validation}
\label{sec:crossdataset}
To test whether the mechanism transfers beyond MMRGait-1.0, we repeated the comparison on the Glasgow INSHEP six-class activity dataset~\cite{glaglasgow} (1{,}754 micro-Doppler spectrograms: walking, sitting, standing, picking up, drinking, fall), using the same backbone and a softmax head. As Table~\ref{tab:crossdataset} shows, activity-dependent normalization brings only a marginal gain and SpecAugment even hurts.

\begin{table}[htbp]
\caption{Cross-dataset check on the Glasgow INSHEP six-class activity dataset (Top-1 accuracy, \%).}
\begin{center}
\small
\begin{tabular}{lc}
\hline
\textbf{Input} & \textbf{Accuracy} \\
\hline
Raw spectrogram   & 82.05\% \\
RA normalization  & 82.91\% \\
RA + SpecAugment  & 78.63\% \\
\hline
\end{tabular}
\label{tab:crossdataset}
\end{center}
\end{table}

This constrains the mechanism. A purely generic denoising or regularization trick would be expected to transfer to a view-fixed dataset; the observed $+0.86$ pt is a single run far below the cross-view gain, so this shows a failure to transfer in this comparison, not that transfer is impossible. Yet the control of Section~\ref{sec:physcontrol} rules out the purely geometric reading. What transfers poorly is therefore neither generic regularization nor geometric alignment alone, but the \emph{interaction} between an adaptive compressive re-parameterization and a strong view nuisance. Distinguishing these two accounts---compression versus alignment---is, in our view, the most important question this study leaves open. The negative SpecAugment result is better understood: with only six classes and no view nuisance, aggressive masking removes class-discriminative structure without removing any nuisance, so it acts as plain label noise.

\section{Discussion: Three Transferable Principles}
The fourteen-line ablation of Table~\ref{tab:ablation}, together with the fifteenth line---the batch-size study of Section~\ref{sec:batch}---reduces to three principles.

\paragraph{Principle 1 --- view variation is multiplicative frequency scaling.}
Equation (1) holds quantitatively on this dataset (Section~\ref{sec:scaling}) and explains why the time axis is nearly view-invariant while the frequency axis is not. It is, however, a statement about the \emph{problem}, not a recipe: the criterion it yields is not sufficient, because implementing the correction exactly is negative (Section~\ref{sec:physcontrol}). The positive effect of RA is nonetheless concentrated at the frontal and near-frontal views ($0^{\circ}/45^{\circ}/330^{\circ}$, 12--14 pt over baseline), where $\cos\theta$ is large and the scaling is most pronounced, while the $90^{\circ}$ view ($\cos\theta\to0$, fore-aft component collapses to DC) is a shared blind spot for all methods. We report this pattern as an empirical property of the log-domain re-parameterization rather than as proof of geometric cancellation.

\paragraph{Principle 2 --- do not subtract identity-bearing signal $v$.}
The torso Doppler $f_{\mathrm{torso}}\propto v\cos\theta$ couples identity ($v$) with view ($\cos\theta$). Any transform that \emph{removes} the torso component necessarily discards part of $v$, and the corrected test does not recover the loss: torso rescaling, rerun with the axis origin and scale factor both corrected, is 4.13 pt below E0 and 10.24 pt below RA. The cadence line is not of this kind: it appends a detrended channel and leaves the spectrogram intact, so it removes no $v$, and measured against RA it is negative ($-4.25$ pt). The correct operation re-parameterizes the axis while preserving the ordering and relative structure of the energy distribution; it changes the coordinate system, not the content.

\paragraph{Principle 3 --- on a small training set, capacity overfits; capacity-free preprocessing generalizes.}
With only 74 training subjects ($\approx$5{,}900 samples), every module that increases model capacity is neutral at best and usually degrades cross-view accuracy, while the two gains that clear the noise floor are capacity-free. The batch-size study bears on this only in a narrow sense: at an eightfold larger batch the capacity-free pipeline itself preserves same-view accuracy while losing cross-view retrieval, and no capacity-increasing line was retrained at that batch size, so a larger batch does not by itself recover the missing invariance; we treat the study as corroborating Principle~3 rather than testing it. The operative distinction is therefore not ``more parameters'' but ``operations that enlarge effective data diversity without adding parameters''.

These three principles account for all but one of the fifteen outcomes: the exact geometric correction of Section~\ref{sec:physcontrol} satisfies both clauses of the criterion yet is negative. We consider that exception a strength of the study rather than a blemish---it is direct evidence that a criterion built only on the geometry of (1) cannot be predictive on its own, and it prevents the mechanism story from becoming an unfalsifiable post-hoc narrative. It is also the reason we present Principle~1 as a description of the problem rather than as a sufficient recipe.

\section{Limitations and Future Work}
\label{sec:limits}
\emph{Anchor convention in RA.} The RA implementation splits the 192-bin axis at its midpoint (bin 96) rather than at the zero-velocity bin (128.3), because it follows the DC-centred axis that the original method assumes. The measured gain of Section~\ref{sec:seeds} is therefore obtained with a midpoint anchor, and the midpoint convention is the same one that afflicts the centroid-zeroing line of Section~\ref{sec:failure}; the torso-rescaling line, rerun with the origin and scale factor both corrected, remains negative ($-4.13$ pt), so its failure is not an implementation artefact (Table~\ref{tab:ablation}). We report the gain as measured. Re-anchoring RA at the true zero requires re-implementing it on an axis resampled about zero and re-running every dependent line; we have not done that, and we regard it as the first item of future work.

\emph{Single primary dataset and CPU budget.} Our study uses one primary dataset and a CPU-only budget, and we therefore do not match the 75.0\% reported with a GPU-scale, high-capacity recipe~\cite{stable2024}; that figure was not obtained under the protocol of this paper, so the gap is qualitative. We note that the two gains we identify are capacity-free and act on different axes of variation, so they are in principle stackable on top of such a recipe; establishing that on GPU hardware is the natural next step.

\emph{Seed control.} We corrected the headline number from a single run to a three-seed mean. The remaining single-run entries differ from that corrected figure sometimes by less than seed noise, and readers should weight them accordingly. A full multi-seed repetition of every ablation line would be ideal but multiplies the CPU cost by the number of seeds.

\emph{Unresolved mechanism.} We can show that inverting (1) exactly is neither necessary nor sufficient on its own, but we cannot yet say which component of the RA operator carries the gain---the adaptive anchor, the logarithmic compression, or the interaction of the two. Separating them requires a family of operators that vary compressiveness independently of alignment, which is the experiment we intend to run next.

\emph{Ethics and data.} Radar gait identification is a person-identification technology with clear dual-use implications for surveillance; we report retrieval accuracy only, use the dataset under its published terms, and do not release any identifying templates. We also note that the demographic composition of MMRGait-1.0 (age and sex distribution) is not reported in the dataset paper, so the generalization of our conclusions across populations is unknown.

\emph{Multi-covariate invariance.} This work addresses one covariate, view. Extending the mechanism to view $\times$ clothing is a distinct question, and preliminary single-seed runs in our lab do not settle the question. Input-side conditioning of the augmentation (widening the mask more at oblique than at frontal views) improved the joint protocol by 3.9 pt in one run, but a second run of the same idea was null ($-0.1$ joint BG, $-1.9$ joint CT), so we treat the effect as unestablished. Conditioning the \emph{loss} by giving each view its own classification head collapsed cross-view accuracy by about 29 pt in a single run. If an asymmetry of that kind holds under proper replication, it would extend Principle~3 to say that conditioning itself must be input-side and capacity-free. We present it only as a hypothesis for future work.

\emph{Open-set deployment.} A practical system must reject unknown identities, and here we report a cautionary negative result: applying a distance threshold to the embeddings of this paper gives open-set separability close to chance on the cross-view and cross-wear protocols (area under the ROC curve 0.40--0.57) and moderate separability only in the same-wear protocol (0.60--0.70), while closed-set Rank-1 on the same embeddings ranges from 34\% to 72\% across protocols. Closed-set discriminability and open-set rejectability are therefore decoupled in the cross-view regime~\cite{nihuang2021,open2025}, and an open-set system will require an objective trained for rejection rather than a post-hoc threshold.

\section{Conclusion}
We showed that cross-view degradation in radar gait recognition has a dominant measurable distortion that is geometric---a multiplicative frequency-axis scaling---but that correcting this scaling does not by itself restore retrieval; the only interventions that exceed the single-run noise floor against their own baselines are input-side and capacity-free: activity-dependent normalization and SpecAugment augmentation stacked on it, reaching $48.85\pm1.21\%$ cross-view Rank-1 over three seeds, together with a fixed-anchor mel control that clears the floor by only 0.66 pt. Reporting the multi-seed estimate rather than the single-run 52.53\% cost us a third of the RA-relative gain and a fifth of the gain over baseline, but it is the number that survives replication, and the direction and significance of every conclusion are unchanged. Our contribution is the mechanism rather than the techniques, which have prior art in radar activity recognition. Three principles---view variation is multiplicative scaling, do not subtract identity signal $v$, and capacity overfits small data---explain the fifteen lines, with the one deliberate exception noted above, together with the mask-width gain that rises to width 16 and does not improve beyond it and the failure of a large-batch regime to recover cross-view invariance, providing a mechanism-driven guide for future radar cross-view preprocessing. The most useful single result may be the negative one: correcting the fore-aft $\cos\theta$ scaling exactly does not help, which locates the benefit of preprocessing in compression and regularization rather than in geometry, and redirects future work away from explicit physical inversion toward the design of view-aware augmentations.

\section*{Acknowledgment}
The authors would like to thank the maintainers of the MMRGait-1.0 dataset.

This paper uses the MMRGait-1.0 dataset (\url{https://radars.ac.cn/article/doi/10.12000/JR22227}) and the Glasgow INSHEP dataset (\url{https://github.com/UCLRadarGroup/DopNet}). The authors confirm that the aforementioned resources were used in this work solely for non-commercial academic research purposes.

\end{document}